\documentclass[a4paper,11pt]{article}
\usepackage{pos}

\title{Evolution and Equilibration of Heavy Quarks in QGP Beyond the Non-Relativistic Limit}

\author[a]{Krishna Rajagopal}
\author*[b]{Bruno Scheihing-Hitschfeld}
\author[c]{Urs Achim Wiedemann}

\affiliation[a]{Center for Theoretical Physics -- a Leinweber Institute, Massachusetts Institute of Technology,\\
  Cambridge, MA 02139, USA}

\affiliation[b]{Kavli Institute for Theoretical Physics, University of California,\\
Santa Barbara, California 93106, USA}

\affiliation[c]{Theoretical Physics Department, CERN,\\
CH-1211 Gen\`eve 23, Switzerland}

\emailAdd{krishna@mit.edu}
\emailAdd{bscheihi@kitp.ucsb.edu}
\emailAdd{urs.wiedemann@cern.ch}

\abstract{The dynamics of heavy quarks in quark-gluon plasma (QGP) formed in heavy ion collisions provide a unique window to characterize its properties. Existing approaches to describe heavy quarks in medium rely either on quasiparticle-based models of QGP, or on assuming that the momentum transfer from the medium follows Gaussian statistics. However, it has been long known that there are no momentum-carrying quasiparticles in the prototypical strongly coupled gauge theory ($\mathcal{N}=4$ supersymmetric Yang-Mills (SYM) theory) and, furthermore, we have recently shown that in this theory the momentum transfer from the medium becomes increasingly non-Gaussian for heavy quarks that are increasingly relativistic~\cite{Rajagopal:2025ukd}. Since then, we showed that the asymmetry of said momentum transfer between energy loss and energy gain — which affects all moments of the distribution — is, in fact, theory-independent~\cite{Rajagopal:2025rxr}. The deviations from Gaussianity can be substantial even at moderate Lorentz boost factors.
In this talk, we present a new framework for calculating how the distribution of heavy quark momenta evolves that encodes all of the non-Gaussian features of the momentum transfer from the medium, all of which can be defined rigorously, from first principles, in QCD or in any gauge theory, without relying on any assumptions regarding the strength of the coupling or the speed of the heavy quark. As an illustrative example, we discuss how heavy quark stopping and equilibration takes place in $\mathcal{N}=4$ SYM theory highlighting clear quantitative differences between the full theory and the Gaussian truncation, and the role of ``survivor bias'' effects. This paves the way towards extracting information about fundamental properties of QGP that have not previously been accessible in ways that are both empirical and reliable.}

\FullConference{13th International Conference on Hard and Electromagnetic Probes of High-Energy Nuclear Collisions (HardProbes2026)\\
21-26 June 2026\\
Nashville, Tennessee, USA\\
 ~\\
MIT-CTP/6171, CERN-TH-2026-324
}

\begin{document}
\maketitle

\noindent
{\bf 1. Introduction: the Brownian Picture of Heavy Quarks and its Limitations.}
Heavy quarks (HQs) are often thought of as Brownian particles as they move through quark-gluon plasma (QGP)~\cite{BrownianLangevinHQ,Moore:2004tg} . They are formed in the early stages of heavy ion collisions together with QGP, and witness its whole evolution before decaying into lighter particles.
This Brownian picture relies on postulating that, during the time that QGP and HQs coexist, many small momentum exchanges add up, leading to a net momentum change whose statistics can be described by a Gaussian distribution. 
Operationally, this picture implies that the Langevin equation
\begin{equation}
    \frac{dp_i }{dt} = - \eta_D p_i + \xi_i \, ,
\end{equation}
determines the physics of HQ kinetic transport in the non-relativistic limit. 
Here, $p_i$ is the momentum of the HQ, $\eta_D$ is the so-called ``drag coefficient,'' and $\xi_i$ is a Gaussian stochastic force characterized by a momentum diffusion coefficient $\kappa$, related to $\eta_D$ by the fluctuation-dissipation theorem~\cite{Kubo1966}. It follows from here that only one number is required as QCD input in order to describe HQs in the non-relativistic limit.
The state of the art of the determination of $\kappa$ includes perturbative results~\cite{kappaHQ} and non-perturbative lattice calculations~\cite{lattice}, 
which put together have provided a very satisfactory result above the crossover temperature~\cite{HotQCD:2025fbd}.

While quite compelling, already in 2006 there were indications that the Brownian picture could not provide a consistent description of HQs into the relativistic regime. The Einstein relation
\begin{equation}
    \kappa_L = 2 M \gamma T \eta_D \label{eq:einstein}
\end{equation}
between the longitudinal momentum diffusion coefficient $\kappa_L$ and the drag coefficient $\eta_D$, which would ensure kinetic equilibration in a Langevin description, 
fails beyond leading logarithmic accuracy at weak coupling~\cite{Moore:2004tg,DuPlessis:2026pyr,DuPlessis:2026qvj}, and also at strong coupling~\cite{AdSCFT,Gubser:2006nz}, where quite strikingly $\kappa_L \propto \gamma^{5/2}$. Here, $M$ is the mass of the HQ, $T$ is the temperature of the surrounding medium, and $\gamma = 1/\sqrt{1-v^2}$ is the HQ Lorentz boost factor. This presented a significant obstacle. In the words of Steven Gubser~\cite{Gubser:2006nz}: ``Because of the dramatic failure of the Einstein relation, it doesn't make sense to plug the trailing string predictions for $\eta_D$, $\kappa_L$ and $\kappa_T$ into a Langevin description of a finite mass quark.'' 
Consequently, it became clear that in order to relate HQ observables to field-theoretic predictions it is necessary to go beyond the Langevin picture,
especially because most HQ data ($R_{AA}$, $v_2$) in heavy-ion collisions come from HQs that are either mildly or very relativistic.

\vspace{0.2cm}

\begin{figure}
    \centering
    \includegraphics[width=0.9\linewidth]{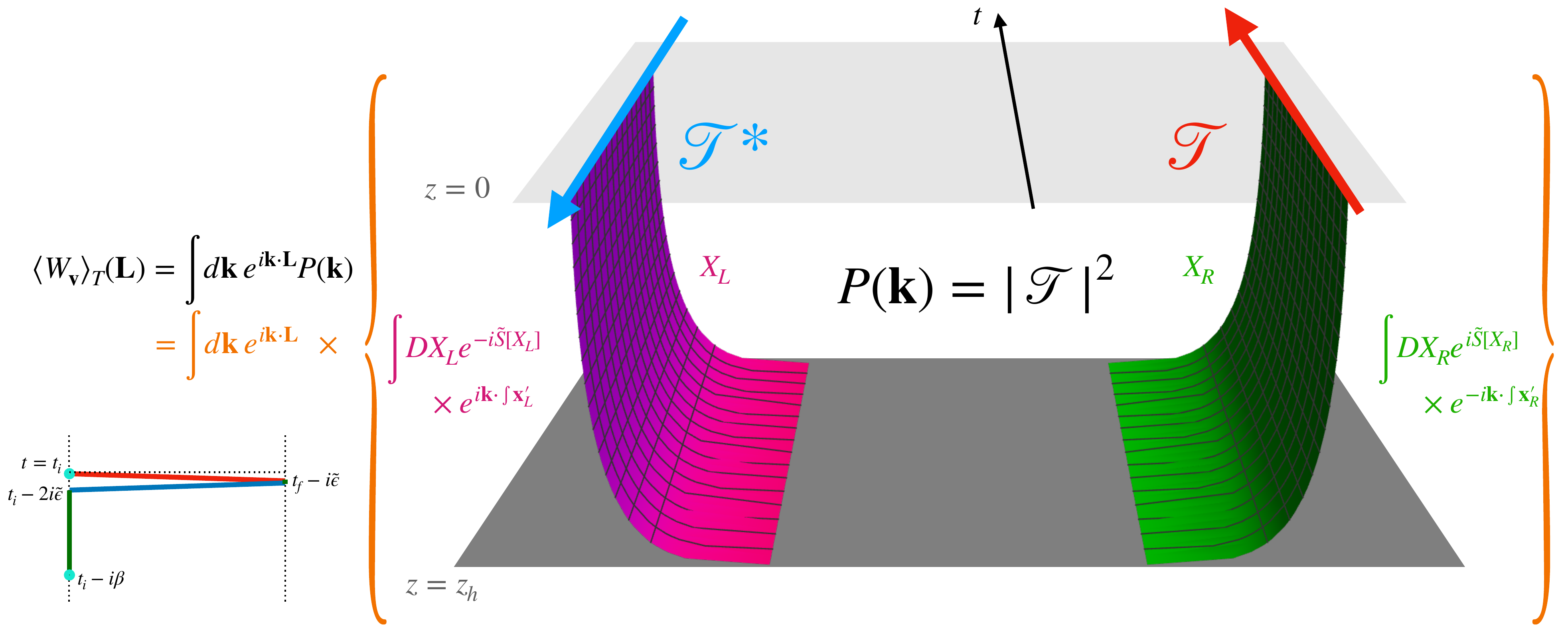}
    \vspace{-0.1in}
    \caption{Schematic representation of the string dynamics underlying the HQ momentum change probability and the corresponding Wilson loop. The expectation value of this Wilson loop is most easily understood as the Fourier transform of the product of an amplitude and a complex conjugate amplitude of a string propagating a specific momentum flow through it.
This momentum appears as the Fourier conjugate variable to the spatial separation between the two Wilson lines ($e^{i {\bf k} \cdot {\bf L}}$), and it appears as a source term to the Nambu-Goto action in each individual amplitude ($e^{i {\bf k} \cdot \int {\bf x}'}$). From the point of view of the string description, this momentum variable is a Lagrange multiplier enforcing that the spatial separation between the lines is ${\bf L}$; integrating over ${\bf k}$ first (instead of the string configurations $X$) yields the usual path integral representation of the Wilson loop in terms of the Nambu-Goto action with Dirichlet boundary conditions. The red and blue arrows on the $z=0$ plane, from which the strings hang, represent the time-ordered and anti-time-ordered branches of the Schwinger-Keldysh contour (inset on the lower left corner of the image). The holographic realization of the corresponding path integral~\cite{RealTimeAdSCFT} proved to be a crucial ingredient for this calculation.}
    \label{fig:strings}
    \vspace{-0.1in}
\end{figure}

\noindent{\bf 2. Momentum Transfer in Strongly Coupled $\mathcal{N}=4$ SYM Theory.}
The resolution to the puzzle presented by Gubser came with the complete calculation of the momentum transfer probability $P({\bf k})$~\cite{Rajagopal:2025ukd} in the strongly coupled field theory where the drag and diffusion coefficients were originally calculated~\cite{AdSCFT}. The calculation proceeded through a careful treatment of the operator ordering in the Wilson loop whose Fourier transform is $P({\bf k})$,  
\begin{equation}
    \langle W_{\bf v}\rangle_T({\bf L})
    = \int d{\bf k}\, e^{i{\bf k} \cdot {\bf L} } P({\bf k};{\bf v}) \, .
\end{equation}
In the gravitational (holographic) description of strongly coupled $\mathcal{N}=4$ SYM, the expectation value of Wilson loops is determined in terms of the Nambu-Goto area of the worldsheet that ``hangs'' from the position where the Wilson lines are located, at the boundary of the AdS spacetime, into the bulk of a higher dimensional AdS spacetime. See Figure~\ref{fig:strings} for more details.

This Wilson loop exhibits a much richer structure than what could have been guessed from the mean energy loss and the momentum diffusion coefficients alone. 
The resulting probability distribution is strongly non-Gaussian, with its longitudinal cumulants $\langle k_L^n \rangle_c$ scaling as $\gamma^{3n/2-1/2}$, consistent with Gubser's finding for the second cumulant. Equilibration is guaranteed through a universal condition~\cite{Rajagopal:2025rxr}
\begin{equation}
    P({\bf k};{\bf v}) = \exp \left({\bf k} \cdot {\bf v}/T \right) P(-{\bf k};{\bf v}) \, ,
\end{equation}
a generalization of the Einstein relation which relates all moments of the distribution. 
As such, a transport description that aims to connect field theoretic results with experimental data must go beyond Gaussian assumptions for the stochastic force that HQs experience.

\vspace{0.1cm}

\noindent
{\bf 3. Evolving a Heavy Quark Distribution in Strongly Coupled Plasma.}
The dynamics that follow from a non-Gaussian momentum change probability can be written in terms of a Kolmogorov equation for the HQ phase space distribution $\mathcal{P}({\bf p}, t )$. Concretely~\cite{Rajagopal:2025ukd},
\begin{equation}
    \partial_t \mathcal{P} = - \sqrt{\lambda} T S_{\rm tot}\!\left(-i\partial_{\bf p};{\bf v}({\bf p})\right) \mathcal{P}
\end{equation}
where $S_{\rm tot}$ is the logarithm of the Wilson loop $ \langle W_{\bf v}\rangle_T({\bf L}) = \exp \left( - \sqrt{\lambda} T t S_{\rm tot}({\bf L};{\bf v}) \right)$.

Parametrizing the HQ distribution in terms of a function $f$ as
\begin{equation}
    \mathcal{P}({\bf p}, t ) = \exp\left( \frac{M}{T} f({\bf p},t) \right)\, ,
\end{equation}
it is possible to then derive a first-order evolution equation for $f$, accurate to leading order in a $1/M$ expansion and retaining all of the non-Gaussian information of the momentum transfer, that in turn determines $\mathcal{P}$~\cite{Rajagopal:2026urq}.
This evolution equation is a Hamilton-Jacobi equation 
\begin{equation}
    \partial_\tau f = - K\left( \frac{\partial f}{\partial {\bf u}} , {\bf u}\right) \, ,
\end{equation}
where ${\bf u} = {\bf p}/M$, with Hamiltonian 
$K({\bf x}, {\bf u}) \equiv S_{\rm tot} \left(- \frac{i{\bf x}}{ T}; {\bf v}({\bf u}) \right) $. This equation may then be solved using Hamilton's equations
\begin{align}
    \dot{\bf x} = - \frac{\partial K}{\partial {\bf u}}\, , & &
    \dot{\bf u} =  \frac{\partial K}{\partial {\bf x}}\, ,
\end{align}
where ${\bf x}$ takes the place of $\partial_{\bf u} f$ as the canonical momentum.

\begin{figure}
    \centering
    \includegraphics[width=0.46\linewidth]{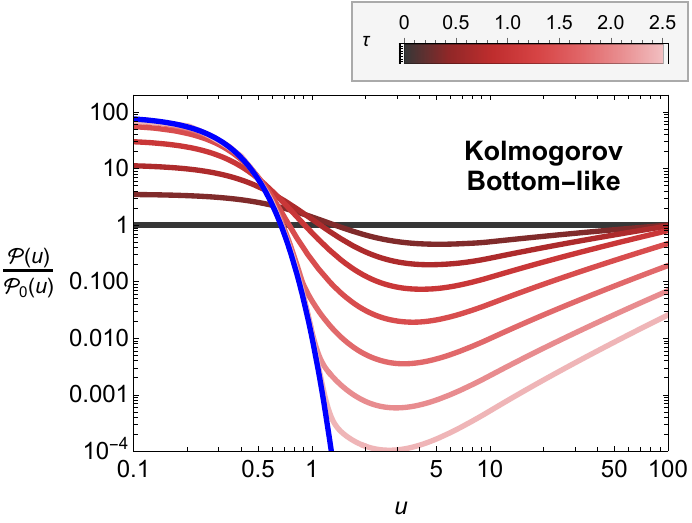}
    \includegraphics[width=0.46\linewidth]{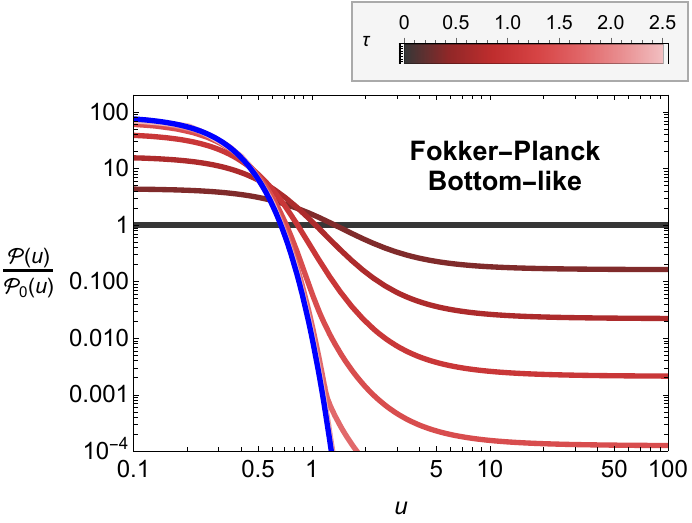}
    \vspace{-0.05in}
    \caption{Ratio of the heavy-quark momentum distribution functions $\mathscr{P}(u,\tau)$ to their initial conditions $\mathscr{P}_0(u) = \mathscr{P}(u,\tau=0)$. Left: evolution of the HQ momentum distribution following the 
    {Kolmogorov}
    equation in $\mathcal{N}=4$ SYM theory. Right: evolution of the HQ momentum distribution following Fokker-Planck (Gaussian) dynamics, with the same drag coefficient but with the diffusion coefficient chosen by hand to satisfy the Einstein relation. Time and momentum have been rescaled as $\tau = t \sqrt{\lambda} T^2/M$ and $u = p/M$, where $\lambda = g^2 N_c$ is the 't Hooft coupling. The ratio of mass to temperature for these figures is $M/T = 4.75/0.2$, comparable to that of a bottom quark in a heavy ion collision. Figure from Ref.~\cite{Rajagopal:2026urq}.}
    \label{fig:solutions}
    \vspace{-0.1in}
\end{figure}

In writing down these equations, we have made the simplifying {assumptions 
that the heavy quark momentum distribution is isotropic and that the medium is homogeneous and infinite,}
appropriate 
for a first study of the dynamics.  
We display sample solutions for bottom-quark-like parameters in Figure~\ref{fig:solutions}, starting from a FONLL-motivated initial condition, comparing the dynamics with all non-Gaussian moments (left panel) versus the simplest Gaussian truncation that leads to thermal equilibrium (right panel). To highlight how the distribution gets modified relative to its initial condition, we show the solutions in terms of the ratio $\mathcal{P}/\mathcal{P}(t=0)$.

As required from first-principles considerations (and, more concretely, by the universal equilibration condition~\cite{Rajagopal:2025rxr}), the dynamics leads to kinetic equilibrium at late times (the blue curves in Figure~\ref{fig:solutions}). In the Kolmogorov case, this is guaranteed by the fact that the evolution operator $K$ is obtained directly from a field theory calculation. In the Fokker-Planck case, it is enforced by choosing the longitudinal momentum diffusion coefficient $\kappa_L$ by hand such that the Einstein relation~\eqref{eq:einstein} is satisfied.

Close to equilibrium (at low momenta $u \lesssim 1$), the two dynamics are qualitatively similar, with only mild differences in the time scale of equilibration.
The most striking difference between the two lies in the high-momentum tail of the distribution: while in the {Fokker-Planck} case the relative suppression of the distribution compared to the initial condition is mostly momentum-independent,  
{with a full description of the Kolmogorov evolution that includes non-Gaussian momentum transfer fluctuations} 
there is a marked relative increase in the occupation at high momentum. {Equilibration of the distribution in the high-momentum regime proceeds much more slowly in the Kolmogorov case because of ``survivor bias'':
heavy quarks that lose least momentum  come to dominate the high-momentum tail of a steeply falling momentum distribution, and
including non-Gaussian momentum transfer fluctuations
makes instances when a heavy quark loses almost no momentum much less rare than would be the case if the momentum transfer fluctuations were Gaussian.}

\vspace{0.1cm}

\noindent{\bf 4. A Look Ahead: Towards Intermediate Coupling Strengths and Phenomenological Studies.}
Ref.~\cite{Rajagopal:2026urq} provided the first study of heavy quark transport in a strongly coupled plasma rooted directly in a QFT calculation. While this is an important step, {given the simplifications in the setup} there are non-trivial tasks that lie ahead in order to connect theory and experiment. 

A key question going forward is to what extent the features we observed in strongly coupled $\mathcal{N}=4$ SYM theory are present in QCD at realistic values of its coupling strength. In particular, whether, or to what extent, the qualitative difference between Gaussian and non-Gaussian dynamics for the tail of the HQ distribution is theory-dependent.
As it turns out, more recent calculations of the same Wilson loop at weak coupling (in $\mathcal{N}=4$ SYM and in QCD) revealed that the form of the {non-Gaussian} momentum {transfer} probability $P({\bf k})$ at large momentum transfer is the same at weak and strong coupling: it is exponential $\exp(-R |k|)$, where the theory- and coupling-dependent \textit{tail exponent} $R$ depends on the HQ velocity and the angle of the momentum transfer relative to it~\cite{DuPlessis:2026pyr,DuPlessis:2026qvj}. This suggests that the statistics of rare events in $P({\bf k})$ may be generally characterized in terms of one parameter, $R$, as the functional form in terms of ${\bf k}$ appears to be universal.
As such, characterizing the velocity and coupling dependence of the tail exponent {empirically} becomes a concrete and crucial {goal for phenomenological studies}.

{In future} phenomenological studies, it will be necessary to embed the HQ dynamics we have studied into {an evolving hydrodynamic QGP background with a realistic initial state,} as well as take into account features of a heavy-ion collision that our formalism does not describe, {including
a realistic (boost-invariant) initial heavy quark momentum distribution
as well as a description of} hadronization. To do this 
together with existing frameworks, it will be necessary to develop an efficient way to sample from the momentum transfer probability $P({\bf k})$. While sampling from the exact distribution would be technically challenging, {the authors of} Ref.~\cite{DuPlessis:2026pyr} have suggested that it may be sufficient to consider simplified models of $P({\bf k})$ provided that they encode the equilibration condition, the drag coefficient, the diffusion coefficients, and the tail exponents as prescribed by the underlying quantum field theory.
{Continued advances in
this direction in concert with embedding the 
Kolmogorov description of
HQ dynamics  into realistic modeling of heavy ion collisions
can provide invaluable insight, enabling the interpretation of experimental measurements of heavy hadron suppression and flow in such collisions in terms of QCD quantities, realizing the vision of using heavy quarks as probes of strongly coupled QGP.}

\vspace{0.2cm}

\noindent
{\bf Acknowledgments.}
Research supported in part by grant NSF PHY-2309135 to the Kavli Institute for Theoretical Physics (KITP); by the U.S.~DOE, Office of Science, Office of Nuclear Physics under grant Contract Number DE-SC0011090; and by grant 994312 from the Simons Foundation. This research has benefited from the Mitchel Postdoctoral Scholar Career Development Fund at KITP.

\end{document}